\documentclass[conference]{IEEEtran}

\usepackage{amsmath,amsfonts,bm}

\def\eqref#1{equation~\ref{#1}}

\def\1{\bm{1}}

\DeclareMathAlphabet{\mathsfit}{\encodingdefault}{\sfdefault}{m}{sl}
\SetMathAlphabet{\mathsfit}{bold}{\encodingdefault}{\sfdefault}{bx}{n}

\def\eqref#1{(\ref{#1})}

\usepackage[numbers,sort&compress]{natbib}
\usepackage{amsmath,amsfonts}
\usepackage{booktabs}
\usepackage{graphicx}
\usepackage{algorithm}
\usepackage{algorithmic}
\usepackage{multirow}
\usepackage{placeins}
\usepackage{xcolor}
\usepackage{tikz}
\usetikzlibrary{arrows.meta,positioning,fit}
\usepackage{xurl}
\usepackage[hidelinks,pdfusetitle]{hyperref}

\title{FedAHZO: Module-Aware Federated Fine-Tuning without Backbone Backpropagation}

\author{\texorpdfstring{%
  \IEEEauthorblockN{Fan He\textsuperscript{1}, Min Liu\textsuperscript{1},
    Hao Lan\textsuperscript{2}, and Jiwu Shu\textsuperscript{2}}
  \IEEEauthorblockA{\textsuperscript{1}Xiamen University, China\\
    \textsuperscript{2}Tsinghua University, China}%
}{Fan He, Min Liu, Hao Lan, Jiwu Shu}}

\begin{document}
\bstctlcite{BSTcontrol}
\maketitle

\begin{abstract}
Federated fine-tuning of large models on edge devices is severely constrained by client memory, computation, and communication bandwidth. While parameter-efficient fine-tuning (PEFT) reduces the trainable footprint, it still requires memory-intensive backpropagation through a frozen backbone. Zeroth-order (ZO) methods eliminate this backward pass, but applying uniform perturbations across heterogeneous trainable modules contributes to severe accuracy degradation on many-class, non-IID data. To overcome such limitations, we present FedAHZO, a communication-computation co-design framework that assigns update fidelity according to module roles. FedAHZO computes exact analytical head gradients to bypass costly head perturbations, applies uncertainty-guided ZO estimation to PEFT parameters, and employs shared client momentum to stabilize heterogeneous training. Furthermore, its round structure enables client-level parallel execution without altering federated semantics. Evaluations show that while existing forward-gradient baselines collapse below 24\% accuracy on many-class tasks, FedAHZO averages 88.1\% on CIFAR-100 and 84.6\% on TinyImageNet across three seeds. Furthermore, FedAHZO requires 3.3--3.7$\times$ fewer sample-forward equivalents and delivers stable 1.63--1.68$\times$ parallel speedups on dual GPUs. FedAHZO thus establishes an accurate, resource-efficient paradigm for federated fine-tuning without backbone backpropagation.

\end{abstract}

\section{Introduction}
\label{sec:intro}

Federated learning (FL) enables distributed clients to collaboratively improve a shared model without transferring their private data~\citep{DBLP:conf/aistats/McMahanMRHA17}. However, as FL increasingly adopts massive transformer-based models for language and vision tasks~\citep{DBLP:conf/nips/VaswaniSPUJGKP17,DBLP:conf/iclr/DosovitskiyB0WZ21}, local fine-tuning demands routinely exceed the compute and memory capacities of participating edge devices. While parameter-efficient fine-tuning (PEFT) mitigates this by restricting optimization to a minimal subset of parameters (e.g., Adapters, LoRA, or bias terms)~\citep{DBLP:conf/iclr/HeZMBN22,DBLP:journals/corr/abs-2403-14608,DBLP:conf/acl/ZakenGR22}, it is not a complete solution. Although this compact trainable footprint makes federated synchronization affordable, it fails to eliminate the primary memory bottleneck: clients must still cache intermediate activations and execute memory-intensive backpropagation through the entire frozen backbone.

Zeroth-order (ZO) optimization offers a compelling alternative: local updates can be estimated from perturbed forward evaluations, avoiding backbone backpropagation and expressing each direction through a seed and a scalar directional derivative~\citep{MeZO}. Existing forward-gradient FL systems exploit this structure to reduce communicated update state~\citep{FwdLLM,DeComFL}. Yet removing backpropagation does not remove optimization cost. Useful estimates may require many perturbed evaluations, and the resulting noisy local trajectories become fragile under heterogeneous data. The difficulty is especially visible when the task contains tens or hundreds of classes: evaluated ZO baselines that remain useful on CIFAR-10 fall to near-random accuracy on CIFAR-100 and TinyImageNet.

We identify the mismatch between module roles and update allocation as an important contributor to this performance drop. The classification head directly maps pretrained features into a new label space and must quickly establish separation among all target classes. PEFT parameters instead refine the feature transformation distributed throughout the backbone. Applying the same random perturbations to both modules forces them to share a limited budget, even though they require different levels of update precision. While using more random directions could improve the head's update, it requires thousands of extra forward evaluations, severely overloading the client's compute capacity. Consequently, using standard ZO methods purely to save communication bandwidth often compromises both computational efficiency and final model quality.

FedAHZO addresses this mismatch through module-aware communication--computation co-design. For the classification head, it derives the exact softmax gradient directly from the head input and prediction error, without constructing a reverse graph through the backbone. The remaining perturbation budget is reserved for PEFT parameters and directed toward uncertainty-selected examples, concentrating forward evaluations on samples that currently carry the strongest training signal. Furthermore, to counteract the drift caused by data heterogeneity and estimation noise, FedAHZO orchestrates training with a shared client momentum. This ensures that new clients inherit an accumulated optimization history, rather than restarting their local zeroth-order trajectories from scratch.

This module-aware design also streamlines system execution. FedAHZO synchronizes only the compact trainable parameters and shared momentum. For constrained networks, PEFT trajectories can be further compressed into reproducible seeds and scalars. Furthermore, a shared initial global state enables concurrent client execution, accelerating rounds without altering federated semantics.

The evaluation demonstrates the effectiveness of this design across diverse language and vision tasks, three PEFT mechanisms, and non-IID client partitions. In the focused three-seed evaluation with ViT-B/16 and BitFit, FedAHZO averages 88.1\% on CIFAR-100 and 84.6\% on TinyImageNet. The broader PEFT comparison further shows that the strongest DeComFL results are 23.4\% and 8.7\%, respectively. Furthermore, the targeted update allocation uses 3.3--3.7$\times$ fewer sample-forward equivalents than the evaluated forward-gradient baselines. On two NVIDIA A30 GPUs, client-level parallel execution reduces mean round latency by 1.63$\times$ and 1.68$\times$ on the two datasets, achieving near-ideal parallel scaling.

This paper makes three contributions:
\begin{itemize}
    \item \textbf{Module-aware optimization without backbone backpropagation.}
    FedAHZO separates the optimization of the prediction head from that of the compact PEFT modules. It replaces noisy perturbation-based estimation for the many-class head with an analytical head gradient, while directing uncertainty-guided ZO estimation toward the PEFT state and the samples where it is most informative.

    \item \textbf{Communication--computation co-design for federated fine-tuning.}
    FedAHZO translates its module-aware optimization into an explicit federated protocol. The default protocol synchronizes only compact adaptation states and shared client momentum, excluding the frozen backbone from round-wise communication. An optional Exact Replay protocol further trades local reconstruction for lower uplink traffic while preserving the PEFT update trajectory.

    \item \textbf{Systematic validation of quality and resource efficiency.}
    Experiments on CIFAR-100 and TinyImageNet show that FedAHZO achieves strong model quality with substantially fewer perturbation evaluations. Ablations identify the contributions of analytical head gradients, uncertainty guidance, and shared momentum, while communication accounting and two-GPU measurements validate its compact synchronization and parallel execution.
\end{itemize}

\section{Background and Motivation}
\label{sec:background}

\subsection{From Backpropagation to Forward-Gradient Fine-Tuning}

We consider synchronous cross-device FL over a frozen pretrained backbone, compact PEFT parameters $\theta_{\mathrm{peft}}$, and a task-specific head $\theta_{\mathrm{head}}$. In each round, the server selects a client set $\mathcal C_r$, distributes a common training state, and aggregates the returned states. PEFT makes this state small enough for federated synchronization, but it does not remove the dominant training dependency on the backbone: conventional PEFT still differentiates through every frozen layer and retains the corresponding activation graph. On memory-constrained clients, reducing the number of trainable parameters is therefore insufficient.

ZO optimization removes this dependency by estimating gradients entirely without backbone backpropagation. Instead of reverse-mode differentiation, it relies on perturbed forward evaluations. For a mini-batch $X$, a standard ZO estimator first computes the clean loss $L_0=L(\theta;X)$. For each random direction $v\sim\mathcal N(0,I)$, it performs just one additional forward evaluation $L_{+}=L(\theta+hv;X)$ and computes
\begin{equation}
\widehat d_v(\theta;X)
=\frac{L_{+}-L_0}{h},
\qquad
\widehat g_v(\theta;X)
=\widehat d_v(\theta;X)v .
\label{eq:zo}
\end{equation}
Here, $\widehat d_v$ estimates the gradient projection from two forward passes, allowing $\widehat g_v$ to construct a parameter update without backpropagation or activation graphs. Reusing $L_0$ limits the cost of each new direction to one extra forward pass, creating a direct trade-off between projection noise and computation. Beyond this trade-off, Equation~\eqref{eq:zo} enables compact communication: with a shared pseudorandom generator, a local ZO step averaging $P$ directions can be exactly reconstructed using a single step seed and $P$ scalar derivatives. Consequently, federated systems face a choice between transmitting these seed--scalar transcripts and exchanging final parameter states directly.

Recent systems navigate this structural choice differently, revealing a strict trade-off between client computation, communication, and noise tolerance. FwdLLM~\citep{FwdLLM} avoids unconstrained local drift by restricting update formation to the server. It carefully aggregates perturbation estimates to control noise, but this server-centric approach forces clients to expend extensive compute on forward evaluations before a stable model update is applied. DeComFL~\citep{DeComFL}, in contrast, executes multiple ZO steps locally and minimizes network traffic by transmitting only the seed--scalar transcripts. While this maximizes bandwidth efficiency, it leaves each client's independent optimization trajectory highly vulnerable to both ZO estimation noise and non-IID data skew.

While these systems successfully bypass backbone backpropagation and compactly communicate updates, they expose a fundamental allocation problem. Despite their distinct communication strategies, both approaches apply ZO perturbations uniformly. Neither considers whether different trainable modules or local examples actually require the same type and fidelity of update. Consequently, avoiding backpropagation does not eliminate computation costs. The real challenge becomes figuring out how to best use a limited budget of forward evaluations.

\subsection{Why Uniform ZO Updates Break Down in Many-Class FL}

The allocation problem becomes acute when federated fine-tuning introduces a new many-class prediction head. The head and the PEFT modules belong to the same trainable state, but they play fundamentally different roles. The randomly initialized head must quickly establish decision boundaries for the target label space, so errors in its early updates directly affect all subsequent feature adaptation. PEFT modules instead make distributed corrections throughout an already pretrained representation. Treating the two as one perturbation space forces the same noisy estimator to solve both problems and divides a limited perturbation budget between them.

Crucially, applying ZO perturbations to the classification head is unnecessary. Once a clean forward pass yields the backbone features and prediction errors, the exact gradient with respect to the linear head parameters can be computed analytically without constructing a reverse graph through the frozen backbone. Uniformly perturbing the head therefore replaces an available high-fidelity update with a noisy ZO estimate. Compensating for this noise in many-class tasks may require substantially more perturbation directions, shifting the bottleneck toward client computation. The observed difficulty of ZO on many-class tasks is thus not an inherent limitation of forward-only execution; rather, it arises in part from expending the limited ZO budget on a module that already admits a direct analytical solution.

The optimization of the PEFT modules presents a second resource allocation problem. Standard ZO methods apply every perturbation direction to every sample in a batch, treating all data equally. Samples with low current loss may provide weaker immediate training signals than difficult examples. Under a fixed computation budget, uniformly evaluating them spends forward passes that could instead be directed toward high-loss, uncertain examples.

Federation further amplifies these resource inefficiencies. Client-local ZO estimates contain random-direction noise that, when combined with heterogeneous (non-IID) data, can increase divergence among local trajectories. Existing systems expose a corresponding trade-off. A server-centric approach can limit drift by accumulating many directions before applying an update, but this increases client computation and may delay model progress. Conversely, independent local updates permit immediate progress but lack a persistent, shared directional signal across participating clients. Increasing the number of directions alone neither creates such a signal nor avoids the associated computation cost.

Together, these resource bottlenecks motivate a module-aware co-design. To resolve the allocation mismatch, FedAHZO derives an analytical gradient with respect to the prediction-head parameters, reserving the ZO budget for PEFT parameters and high-loss, uncertain examples. Stabilizing local progress across heterogeneous clients further motivates a compact, shared optimization state. Since these choices dictate both client computation and network payload, the optimization rule and communication protocol are explicitly co-designed. The next section details how FedAHZO realizes this without backbone backpropagation.

\section{FedAHZO Design}
\label{sec:method}
Driven by the need to resolve this resource mismatch, FedAHZO decouples the optimization of the compact trainable state $\theta=(\theta_{\mathrm{peft}},\theta_{\mathrm{head}})$ over a frozen backbone. The design allocates update fidelity according to module roles: it computes the exact analytical gradient with respect to the task-head parameters and reserves budgeted ZO estimation for the PEFT state. Both gradient signals are then fed into the same local optimizer, and the federated protocol carries their state across rounds. This section develops this module-aware local update before detailing global synchronization at the server.

\subsection{Analytical Head Gradient}
\label{subsec:head_tuning}

Let $H\in\mathbb R^{B\times d}$ be the cached output of the frozen backbone for a batch of $B$ examples, and let a linear classification head have weights $W\in\mathbb R^{C\times d}$ and bias $b\in\mathbb R^C$. With probabilities $P=\operatorname{softmax}(HW^\top+b)$ and one-hot targets $Y$, the cross-entropy gradients are
\begin{equation}
\nabla_W L=\frac{1}{B}(P-Y)^\top H,
\qquad
\nabla_b L=\frac{1}{B}\mathbf 1^\top(P-Y).
\label{eq:head}
\end{equation}
Equation~\eqref{eq:head} mathematically equals the gradients produced by standard reverse-mode differentiation. In practice, FedAHZO computes them directly via matrix operations immediately after the clean forward pass. By caching only the low-dimensional backbone output $H$, the system derives these analytical head gradients without building or storing a reverse activation graph.

This analytical approach yields two critical system advantages. First, it effectively removes zeroth-order estimation noise from the classification head---an important intervention since the head's optimization difficulty scales directly with the number of target classes. Second, because the analytical head gradient is computed over the entire local batch, it structurally decouples the head's trajectory from the uncertainty-guided sample selection used for the PEFT modules (Sec.~\ref{subsec:peft_tuning}). By explicitly synchronizing these compact head parameters during the federated round, FedAHZO secures exact gradient quality at a fixed communication cost. This design directly trades a bounded network payload for a massive reduction in client computation, bypassing the extensive forward evaluations otherwise required to estimate many-class updates from random directions.

\subsection{Uncertainty-Guided PEFT Estimation}
\label{subsec:peft_tuning}

As established, uniformly evaluating perturbed directions across an entire batch wastes limited computation on low-loss examples that offer little gradient signal. To maximize the utility of a fixed ZO budget, FedAHZO explicitly directs its PEFT evaluations toward highly uncertain examples.

Given a local batch $X$ of size $B$, FedAHZO leverages the initial clean forward pass to record the cross-entropy loss of each sample. It then selects the $k$ examples with the highest loss. This selected subset is split into $M=\lceil k/b\rceil$ micro-batches of size at most $b$. For every micro-batch and each of $P$ random directions, FedAHZO applies the standard ZO estimator exclusively to $\theta_{\mathrm{peft}}$. The resulting update is formulated as:
\begin{equation}
\begin{aligned}
g_{\mathrm{peft}}=\frac{1}{MP}\sum_{j=1}^{M}\sum_{p=1}^{P}
&\frac{L(\theta_{\mathrm{peft}}+hv_{j,p};X_j)}{h}v_{j,p}\\[-2pt]
&-\frac{L(\theta_{\mathrm{peft}};X_j)}{h}v_{j,p}.
\end{aligned}
\label{eq:peft}
\end{equation}

By ranking examples based on their initial loss, FedAHZO concentrates its forward evaluations on the hardest samples that provide the most useful training signals. Micro-batching bounds the working memory required per perturbation step while retaining stable direction-level averaging.
\subsection{Federated Optimization and Communication Protocols}
\label{subsec:momentum}

The analytical head gradient and uncertainty-guided PEFT estimate define how a client constructs its local gradient. FedAHZO next couples the resulting updates across local steps and federated rounds. To accommodate varying bandwidth and compute constraints, FedAHZO introduces two communication protocols for synchronizing the resulting state: Direct and Exact Replay.

\textbf{Shared client momentum.} Motivated by prior work on local momentum and shared optimizer state in heterogeneous federated learning~\citep{DBLP:conf/nips/KarimireddyJKMR21,DBLP:conf/iclr/ChengHWY24}, FedAHZO maintains compact parameters $\theta^r$ and a same-sized momentum state $m^r$ at the server. At the beginning of round $r$, every selected client initializes its local optimizer from the same $(\theta^r,m^r)$. At local step $t$, client $i$ combines the analytical head gradient and the ZO PEFT estimate into $g_i^{r,t}$ and applies
\begin{equation}
m_i^{r,t}=\beta m_i^{r,t-1}+g_i^{r,t},\qquad
\theta_i^{r,t}=\theta_i^{r,t-1}-\eta_t m_i^{r,t}.
\label{eq:local-momentum}
\end{equation}
After $T_i$ local steps, the server aggregates both final states with weights $w_i$ satisfying $\sum_iw_i=1$:
\begin{equation}
\theta^{r+1}=\sum_{i\in\mathcal C_r}w_i\theta_i^{r,T_i},
\qquad
m^{r+1}=\sum_{i\in\mathcal C_r}w_i m_i^{r,T_i}.
\label{eq:server}
\end{equation}
The aggregated momentum carries optimization history into the next round. Every selected client therefore begins from a common optimization history before following its independent local trajectory. Algorithm~\ref{alg:client} summarizes the complete client update. The evaluated configuration uses equal client weights, $w_i=1/|\mathcal C_r|$.

\begin{algorithm}[H]
\caption{Client update in FedAHZO}
\label{alg:client}
\begin{algorithmic}[1]
\REQUIRE $\theta^r,m^r$, local data, steps $T$, $k,b,P$
\STATE $\theta_i^{r,0}\gets\theta^r$; $m_i^{r,0}\gets m^r$
\FOR{$t=1$ to $T$}
  \STATE Run a clean forward pass and cache head input $H$
  \STATE Compute $g_{\mathrm{head}}$ by Eq.~\eqref{eq:head}
  \STATE Select top-$k$ examples by clean loss
  \STATE Compute $g_{\mathrm{peft}}$ by Eq.~\eqref{eq:peft}
  \STATE $g_i^{r,t}\gets(g_{\mathrm{peft}},g_{\mathrm{head}})$
  \STATE Update $(m_i^{r,t},\theta_i^{r,t})$ by Eq.~\eqref{eq:local-momentum}
\ENDFOR
\STATE \textbf{return} the Direct state or Exact Replay transcript
\end{algorithmic}
\end{algorithm}

\textbf{Direct protocol.} The server broadcasts $(\theta^r,m^r)$ to each selected client and receives $(\theta_i^{r,T_i},m_i^{r,T_i})$ after local optimization. For compact-state size $S$, the downlink and uplink each contain $2S$, yielding a conservative $4S$ communication cost. Every client starts from the same round state, interacts with no other client during local optimization, and synchronizes only at Eq.~\eqref{eq:server}. Clients may take different numbers of local steps, because aggregation depends only on their final parameter and momentum states.

\textbf{Exact Replay.} For deployments that prioritize lower logical uplink traffic, Exact Replay replaces the final PEFT parameter and momentum vectors with a deterministic transcript. The server still sends the complete initial $(\theta^r,m^r)$. At each local step, the client records the PEFT direction seed and scalar directional derivatives, while the final analytical-head parameters and head momentum remain explicit because they cannot be reconstructed from PEFT projections. The server regenerates the PEFT directions and replays clipping, momentum, and parameter updates in their original order before applying Eq.~\eqref{eq:server}.

Exactness requires fixed parameter ordering, dtypes, seed derivation, clipping order, and step counts. Under these conditions, a trajectory-level consistency audit obtains zero maximum error between Direct and reconstructed PEFT parameters and momentum. Transmitting only the parameter difference ($\Delta \theta$) is insufficient when a client performs multiple local steps ($T_i>1$). This aggregated difference obscures the exact final momentum required for the server's update (Sec.~\ref{sec:resources}). To ensure exactness, FedAHZO defaults to the Direct protocol, which explicitly synchronizes the full parameter and momentum states. For bandwidth-constrained scenarios, Exact Replay provides a lossless alternative: it perfectly reconstructs the client's trajectory on the server, trading computational time for reduced uplink traffic.

\section{Resource and Execution Analysis}
\label{sec:resources}

\subsection{Communication Cost}

Let $S$ be the serialized size of all trainable PEFT and head parameters, and let $H$ be the size of the head parameters. One random seed occupies $q_s$ bytes and one scalar directional derivative occupies $q_v$ bytes. For the ZO baselines, $P$ denotes the number of perturbation directions and $T_i$ the number of local steps on client $i$. For FedAHZO-Replay, $J$ is the number of uploaded PEFT directional derivatives per local step. Finally, $Q_i^r$ denotes the DeComFL replay history needed to bring client $i$ from its last participation to round $r$. Table~\ref{tab:comm} reports the resulting bidirectional payload per participating client and round. The frozen backbone is provisioned before fine-tuning. The accounting excludes transport headers, serialization metadata, and retransmissions, so it represents algorithm-level payload rather than measured network traffic.

\begin{table*}[t]
\centering
\caption{Per-client communication cost in one round. $Q_i^r$ grows with the rounds missed by client $i$. FedAHZO-Direct is the main protocol.}
\label{tab:comm}
\setlength{\tabcolsep}{4.5pt}
\begin{tabular}{lcccl}
\toprule
Method & Uplink & Downlink & Total & Exchanged state \\
\midrule
FedAvg & $S$ & $S$ & $2S$ & parameters \\
FedAvgM & $S$ & $2S$ & $3S$ & parameters; global momentum \\
FwdLLM & $Pq_v$ & $S+Pq_s$ & $S+P(q_s+q_v)$ & parameters; seeds/projections \\
DeComFL & $T_iPq_v$ & $Q_i^r+T_iPq_s$ & $Q_i^r+T_iP(q_s+q_v)$ & replay history; seeds/projections \\
\midrule
\textbf{FedAHZO-Direct} & $2S$ & $2S$ & $4S$ & parameters; client momentum \\
FedAHZO-Replay & $2H+T_i(q_s+Jq_v)$ & $2S$ & $2S+2H+T_i(q_s+Jq_v)$ & head state; PEFT transcript \\
\bottomrule
\end{tabular}
\end{table*}

Existing methods establish different bidirectional payloads. FedAvg transmits one compact parameter vector in each direction. The evaluated FedAvgM additionally broadcasts its global momentum to selected clients, giving an uplink of $S$, a downlink of $2S$, and a total payload of $3S$. FwdLLM~\citep{FwdLLM} sends the compact parameters and $P$ seeds on the downlink (remaining linear in $S$), and the client returns $P$ scalar projections on the uplink. DeComFL~\citep{DeComFL} avoids parameter-vector transfers entirely: the server downlinks the seed--scalar history required to reconstruct updates since the client's last participation (making the payload dependent on a gap $Q_i^r$), and the client uplinks $T_iP$ scalar projections.

FedAHZO makes bidirectional optimizer-state synchronization explicit. Following Eq.~\eqref{eq:server}, FedAHZO-Direct broadcasts $(\theta^r,m^r)$ and returns the final local state $(\theta_i^{r,T_i},m_i^{r,T_i})$. Its per-client cost is therefore $4S$, or $4NS$ for $N$ selected clients under unicast. Compared with FedAvgM, the additional $S$ of uplink state carries the client-final momentum required by FedAHZO's aggregation rule. Because $S$ contains only the compact trainable state, this cost remains independent of the frozen backbone size.

Although restricted to the compact trainable state, explicitly synchronizing the client's final momentum inevitably inflates the uplink payload. To reduce this traffic, one might instinctively transmit only the total parameter displacement $(\theta_0-\theta_T)$ rather than the full local state. However, this compression is insufficient because it obscures the client's final momentum. Under a constant learning rate $\eta$, Eq.~\eqref{eq:local-momentum} implies that the parameter displacement is proportional to the sum of all intermediate momentums:

\begin{equation}
(\theta_0-\theta_T)/\eta=\sum_{t=1}^{T}m_t.
\label{eq:momentum-sum}
\end{equation}
Crucially, this sum does not uniquely determine the final momentum $m_T$ required for aggregation. For example, with $T{=}2$ and $m_0{=}0$, the gradient sequences $(g_1,g_2)=(0,0)$ and $(a,-(1+\beta)a)$ produce the same zero parameter displacement but leave final momentums of $0$ and $-a$, respectively. A parameter delta is therefore insufficient to reproduce FedAHZO's local state.

FedAHZO-Replay resolves this ambiguity by recording the random seeds and directional derivatives that define each PEFT step. For $J$ directional derivatives per local step, its trace costs
\begin{equation}
Q(T_i)=T_i(q_s+Jq_v),
\label{eq:trace}
\end{equation}
and the total payload is $2S+2H+Q(T_i)$. Relative to Direct, Replay saves
\begin{equation}
4S-\bigl(2S+2H+Q(T_i)\bigr)=2(S-H)-Q(T_i)
\label{eq:replay-saving}
\end{equation}
bytes per client and round. Replay therefore reduces communication exactly when $Q(T_i)<2(S-H)$: its advantage grows with the non-head PEFT state and shrinks with longer local trajectories or more recorded directions. The saving is obtained by moving work rather than removing it---the server must store the trace and replay its ordered PEFT steps to reconstruct the final parameters and momentum.

FedAHZO-Direct prioritizes stable optimization and simple execution over minimum payload. It exchanges compact parameters and momentum in both directions, yielding $4S$ per round---one additional $S$ over FedAvgM. This extra uplink preserves the client-final momentum without server-side reconstruction. Since $S$ contains only the PEFT and head states, the cost is independent of the frozen backbone, local step count, and perturbation budget. Exact Replay offers a lower-bandwidth alternative by shifting reconstruction to the server.

\subsection{Computation Cost and Client State}

To evaluate computation independently of hardware, we use \emph{sample-forward equivalents} (SFEs), where one SFE is the cost of forwarding one sample. Let $B$ denote the local batch size, $P$ the number of perturbation directions, and $k$ the number of uncertainty-selected samples. A method that evaluates one clean batch and then perturbs the full batch along every direction costs $B+BP$ SFEs. FwdLLM instead evaluates positive and negative perturbations for every direction, costing $2BP$ SFEs. FedAHZO reuses its clean evaluation of all $B$ samples for the analytical head gradient and sample selection, but applies the $P$ perturbations only to the selected $k$ samples. Its per-step cost is therefore
\begin{equation}
C_{\mathrm{FedAHZO}}=B+kP,
\end{equation}
saving $P(B-k)$ SFEs. The subset size $k$ explicitly controls the trade-off between optimization coverage and compute. If $k$ increases to $B$, every sample is perturbed and the computational savings vanish entirely. By concentrating the ZO budget on the least certain samples ($k \ll B$), FedAHZO avoids wasting compute on uninformative data.

Beyond computation, FedAHZO significantly reduces the client's memory footprint. Because it relies on forward perturbations rather than reverse-mode backpropagation, it eliminates the need to store a massive backbone activation graph. The training state is restricted to the frozen inference model, compact parameters $\theta$, momentum $m$, the current data batch, and cached head inputs. Consequently, the optimizer state scales strictly with the PEFT parameters. While this provides a theoretical structural advantage, realized peak memory is naturally subject to practical engineering factors such as CUDA kernels, memory allocation, and data precision.

\subsection{Client-Level Parallelism}

Beyond individual memory and computation savings, FedAHZO's decoupled state formulation naturally dictates its multi-client execution semantics. At the beginning of a round, every selected client reads the same immutable global state $(\theta^r,m^r)$ and produces its local result without depending on another client's intermediate state. FedAHZO's momentum synchronization therefore preserves the standard round-level independence of federated clients rather than serializing their execution. Direct local updates and the reconstruction of separate Replay traces can consequently be scheduled as independent client tasks. Aggregation remains the only round-level synchronization point, leaving Eq.~\eqref{eq:server} unchanged.

For $N$ selected clients with work $W_1,\ldots,W_N$, sequential work is $W=\sum_i W_i$. On $G$ workers, any schedule has span bounded below by
\begin{equation}
T_G\geq \max\!\left(\max_i W_i,\frac{W}{G}\right).
\label{eq:parallel-span}
\end{equation}
When client work is balanced, an ideal schedule has span $\lceil N/G\rceil W_c$ and speedup $N/\lceil N/G\rceil$, approaching $G$ as $N$ grows. While parallel execution reduces the overall time span, it does not decrease the total computation or communication workload. Practical speedup is inherently limited by system overheads such as client imbalance, worker startup delays, server aggregation, and the memory cost of replicated model residency. To navigate these physical constraints, FedAHZO extracts parallelism strictly at the client level, achieving the appropriate task granularity for system acceleration while preserving the ordered optimization trajectory within each local client.

\section{Evaluation}
\label{sec:eval}

In our evaluation, we systematically verify the practical viability of FedAHZO's communication-computation co-design across four dimensions:
\begin{itemize}
    \item \textbf{RQ1 (Model Quality):} Does FedAHZO restore useful accuracy and convergence on challenging many-class tasks compared to forward- and backward-training baselines?
    \item \textbf{RQ2 (Design Ablation):} How crucial is the module-aware optimization, and what is the individual contribution of each component to the overall performance?
    \item \textbf{RQ3 (Resource Efficiency):} What are the concrete computation and communication trade-offs achieved by the system?
    \item \textbf{RQ4 (System Acceleration):} Do independent client updates deliver wall-clock speedups?
\end{itemize}

\subsection{Experiment Setup}

\textbf{Models and tasks.} We evaluate RoBERTa-base~\citep{liu2019roberta} on NLP benchmarks (SST-2, AGNEWS) using BitFit, and ViT-B/16~\citep{DBLP:conf/iclr/DosovitskiyB0WZ21} on vision benchmarks (CIFAR-10, CIFAR-100, TinyImageNet). Our vision experiments compare three parameter-efficient configurations alongside the task head: Adapter with bottleneck width 8, LoRA with rank-8 query and value updates, and BitFit which trains only transformer biases.

\textbf{Federated setting.} We simulate 100 clients over 100 rounds, selecting five clients per round. We adopt pathological label skew, assigning $s$ classes per client ($s=5$ for CIFAR-10, and $s=50$ for CIFAR-100 and TinyImageNet). To evaluate system robustness under severe heterogeneity, we also test an extreme CIFAR-100 scenario with $s=5$. The default local update policy is one local epoch. We additionally evaluate a 5-step policy ($K=5$) to provide a lower-compute baseline.

Unless stated otherwise, FedAHZO uses $B{=}64$, $k{=}16$, $P{=}8$, $h{=}10^{-3}$, a clipping norm of 1.0, learning rates of 0.1 for the PEFT parameters and head, and client momentum $\beta{=}0.9$. The evaluated implementation accumulates the fixed-scale estimate $\widetilde g_{\mathrm{peft}}=hMP\,g_{\mathrm{peft}}$ before group-wise norm clipping; all reported FedAHZO and Exact Replay results follow this convention.

\textbf{Baselines and measurement.} We compare FedAHZO with two backward-training references, FedAvg and FedAvgM~\citep{DBLP:conf/aistats/McMahanMRHA17,DBLP:conf/iclr/ChengHWY24}, and two methods that avoid backbone backpropagation, FwdLLM and DeComFL~\citep{FwdLLM,DeComFL}. The evaluated FedAvgM supplies its global momentum to selected clients. Unless stated otherwise, all methods use the same model and PEFT choice, client partition, participation rate, and 100-round budget; each baseline retains its own update rule and perturbation configuration. The broad task--PEFT comparison reports best test accuracy, while the focused ViT-B/16--BitFit experiments use seeds $\{0,1,2\}$ and report mean $\pm$ sample standard deviation. We report model quality, rounds to target, algorithm-level communication payload, and SFE. To assess practical scalability, we conduct dedicated wall-clock measurements specifically for matched parallel executions of FedAHZO. This physical evaluation reports synchronized round latency on one or two NVIDIA A30 GPUs. We guarantee profiling stability by recording 20 active rounds across three independent repeats after discarding three warm-up rounds.

\subsection{RQ1: Many-Class Accuracy and Convergence}

\begin{table*}[t]
\centering
\caption{Best test accuracy (\%) across tasks and PEFT choices. NLP uses BitFit; vision reports Adapter, LoRA, and BitFit separately. Bold marks the best evaluated method without backbone backpropagation.}
\label{tab:accuracy}
\setlength{\tabcolsep}{3.2pt}
\begin{tabular}{lcc|ccc|ccc|ccc}
\toprule
& \multicolumn{2}{c|}{NLP (BitFit)} & \multicolumn{3}{c|}{CIFAR-10} & \multicolumn{3}{c|}{CIFAR-100} & \multicolumn{3}{c}{TinyImageNet} \\
Method & SST-2 & AGNEWS & Adapter & LoRA & BitFit & Adapter & LoRA & BitFit & Adapter & LoRA & BitFit \\
\midrule
FedAvg & 90.2 & 89.7 & 98.1 & 97.6 & 98.1 & 86.8 & 87.2 & 88.2 & 83.2 & 83.6 & 84.0 \\
FedAvgM & 91.1 & 92.1 & 98.5 & 98.4 & 98.3 & 91.3 & 90.4 & 90.2 & 87.4 & 85.7 & 87.2 \\
\midrule
FwdLLM & 87.6 & 86.7 & 92.3 & 92.2 & 95.3 & 22.3 & 19.7 & 20.0 & 6.2 & 7.6 & 7.1 \\
DeComFL & 87.4 & 86.9 & 85.7 & 87.6 & 94.5 & 20.2 & 19.4 & 23.4 & 6.1 & 8.7 & 7.2 \\
\textbf{FedAHZO} & \textbf{89.0} & \textbf{88.4} & \textbf{96.9} & \textbf{96.3} & \textbf{97.5} & \textbf{86.1} & \textbf{84.2} & \textbf{88.0} & \textbf{84.1} & \textbf{82.3} & \textbf{84.9} \\
\bottomrule
\end{tabular}
\end{table*}

We first examine whether fine-tuning without backbone backpropagation remains effective as the label space grows, and whether the result holds across tasks and PEFT choices. Table~\ref{tab:accuracy} reveals a qualitative change as the label space grows. On CIFAR-10, every method produces a usable model. On CIFAR-100, the strongest FwdLLM and DeComFL results are 22.3\% and 23.4\%, whereas FedAHZO reaches 88.0\% with BitFit. On TinyImageNet, their strongest results are 7.6\% and 8.7\%, compared with 84.9\% for FedAHZO. FedAvgM remains the strongest overall method, but requires backbone backpropagation; among methods that avoid it, FedAHZO is consistently strongest across all reported task--PEFT combinations. Because BitFit achieves the highest FedAHZO accuracy across all three vision datasets, we use it in the subsequent focused experiments. The Adapter and LoRA results in Table~\ref{tab:accuracy} show that the observed many-class advantage is not specific to BitFit.

\begin{figure*}[t]
\centering
\makebox[\textwidth][c]{%
\begin{minipage}[b]{0.285\textwidth}
  \centering
  \includegraphics[width=\linewidth]{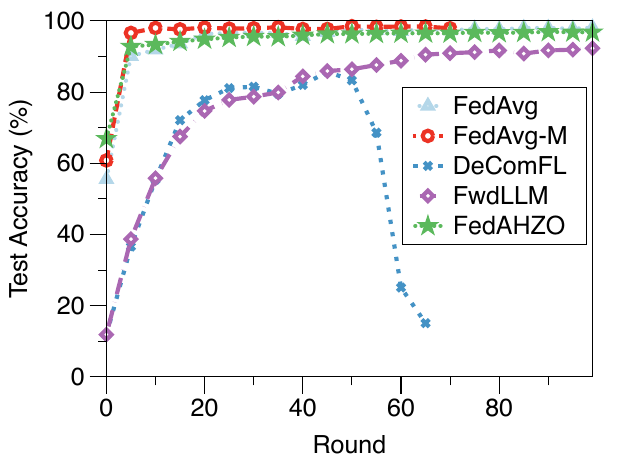}
  \small (a) CIFAR-10, Adapter
\end{minipage}\hspace{0.025\textwidth}%
\begin{minipage}[b]{0.285\textwidth}
  \centering
  \includegraphics[width=\linewidth]{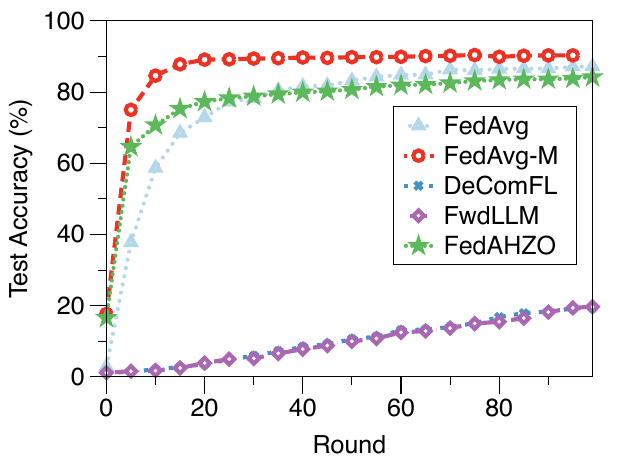}
  \small (b) CIFAR-100, LoRA
\end{minipage}\hspace{0.025\textwidth}%
\begin{minipage}[b]{0.285\textwidth}
  \centering
  \includegraphics[width=\linewidth]{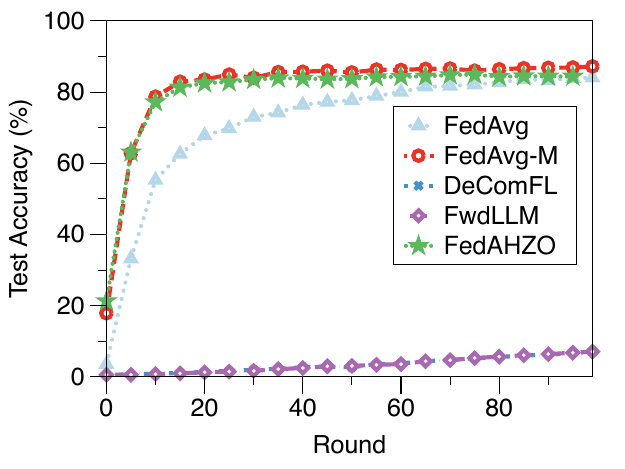}
  \small (c) TinyImageNet, BitFit
\end{minipage}%
}
\caption{Test accuracy over communication rounds for representative task--PEFT configurations. FedAHZO continues to converge as the label space grows, whereas FwdLLM and DeComFL stall on the many-class tasks.}
\label{fig:convergence}
\end{figure*}

Best-checkpoint accuracy alone does not show whether a method learns steadily or merely reaches a transient peak. Figure~\ref{fig:convergence} therefore plots test accuracy over communication rounds for representative configurations spanning 10 to 200 classes. All methods obtain useful accuracy on CIFAR-10. As the label space grows, however, FwdLLM and DeComFL stagnate at low accuracy, whereas FedAHZO continues to improve.

We further stress this behavior by reducing the CIFAR-100 partition from 50 to five classes per client (Table~\ref{tab:extreme}). Under this stronger heterogeneity, FedAHZO reaches 87.6\%, compared with 3.5\% for FwdLLM and 4.4\% for DeComFL. Although it remains 1.5 points behind FedAvgM, FedAHZO preserves useful accuracy without backbone backpropagation.

\begin{table}[t]
\centering
\caption{Best test accuracy (\%) under extreme non-IID CIFAR-100 ($s{=}5$ classes per client). Bold marks the best method without backbone backpropagation.}
\label{tab:extreme}
\setlength{\tabcolsep}{7pt}
\begin{tabular}{lr}
\toprule
Method & Accuracy \\
\midrule
FedAvg & 85.6 \\
FedAvgM & 89.1 \\
\midrule
FwdLLM & 3.5 \\
DeComFL & 4.4 \\
\textbf{FedAHZO} & \textbf{87.6} \\
\bottomrule
\end{tabular}
\end{table}

\subsection{RQ2: Effectiveness of Module-Aware Optimization}
\label{sec:ablation}

We use controlled ablations to identify which design choices support FedAHZO's many-class accuracy. We first evaluate momentum and sample selection, and then isolate the head-update strategy. Table~\ref{tab:ablation} changes one component at a time under fixed model and PEFT settings: it removes momentum, replaces uncertainty-guided selection with random selection, or extends perturbations to all samples.

\begin{table}[t]
\centering
\caption{Component ablation with ViT-B/16 and BitFit (best test accuracy, \%). ``All samples'' applies the same $P$ directions to all 64 samples.}
\label{tab:ablation}
\setlength{\tabcolsep}{4pt}
\begin{tabular}{lrrr}
\toprule
Configuration & CIFAR-10 & CIFAR-100 & TinyImageNet \\
\midrule
FedAHZO & 97.5 & 88.0 & 84.9 \\
w/o momentum & 95.8 & 80.4 & 80.8 \\
random selection & 97.0 & 87.4 & 83.0 \\
all samples & 97.8 & 88.5 & 85.0 \\
\bottomrule
\end{tabular}
\end{table}

\textbf{Momentum.} Removing momentum reduces accuracy by 1.7, 7.6, and 4.1 points across the three vision tasks. The larger drops on the many-class tasks show the value of carrying a shared optimization direction across heterogeneous, noisy local updates.

\textbf{Sample selection.} Replacing uncertainty-guided selection with random selection costs up to 1.9 points. Perturbing all samples improves accuracy by at most 0.5 points but requires four times the perturbation work. Selecting 16 of 64 samples therefore retains nearly all observed accuracy while concentrating the budget on one quarter of the batch.

\textbf{Head update.} To quantify the benefit of decoupling the classification head from ZO estimation in many-class learning, Table~\ref{tab:hp} isolates the head update policy. We hold the PEFT and training setups constant, comparing FedAHZO's analytical head gradient against ZO head perturbations scaled from 128 to 4,096 directions. This budget scaling tests whether additional compute can close the accuracy gap. With 128 random directions, head perturbation trails the analytical head gradient by 4.9 points on CIFAR-100 and 9.1 points on TinyImageNet. Even 4,096 directions leave gaps of 0.3 and 1.8 points. The analytical head gradient therefore provides higher many-class accuracy while avoiding random directions on the head.

\begin{table}[t]
\centering
\caption{Head-update comparison under matched PEFT settings (best test accuracy, \%). The analytical head gradient uses no random head directions.}
\label{tab:hp}
\setlength{\tabcolsep}{4pt}
\begin{tabular}{lrrr}
\toprule
Head update & Directions & CIFAR-100 & TinyImageNet \\
\midrule
Analytical & -- & 88.0 & 84.9 \\
Perturbation & 128 & 83.1 & 75.8 \\
Perturbation & 1024 & 86.5 & 81.5 \\
Perturbation & 4096 & 87.7 & 83.1 \\
\bottomrule
\end{tabular}
\end{table}

\subsection{RQ3: Computation--Communication Trade-off}
\label{subsec:config-choice}

RQ3 evaluates FedAHZO's computation and communication costs. We first compare gradient-estimation work across methods, and then examine the trade-offs introduced by local-update and communication-protocol choices.

\textbf{Computation Efficiency.} To evaluate algorithmic cost independent of hardware, Table~\ref{tab:compute} normalizes per-step computation using Sample-Forward Equivalents (SFEs), where one SFE equals one sample forward evaluation. For a local batch of $B{=}64$, traditional FedAvg requires approximately $3B$ (192) SFEs, accounting for one forward and a coarse estimation of two forward-equivalent backward passes. Existing ZO methods far exceed this baseline because they apply perturbations uniformly across all data: FwdLLM evaluates symmetric perturbations for every sample ($2BP$), while DeComFL evaluates a clean batch plus full-batch perturbations ($B{+}BP$).

In contrast, FedAHZO strictly bounds its computation by reusing the clean forward pass and perturbing only the $k$ most uncertain samples, yielding a cost of $B{+}kP$ SFEs. Under its optimal configuration ($k{=}16, P{=}8$), FedAHZO requires exactly 192 SFEs. This demonstrates that FedAHZO successfully matches the theoretical compute footprint of conventional backpropagation (FedAvg), while requiring 3.33$\times$ and 3.67$\times$ fewer evaluations than FwdLLM and DeComFL, respectively. Consequently, FedAHZO achieves superior performance through targeted uncertainty guidance rather than an inflated perturbation budget.

\begin{table}[t]
\centering
\caption{Per-step computation cost.}
\label{tab:compute}
\footnotesize
\setlength{\tabcolsep}{2.1pt}
\begin{tabular}{lcccc}
\toprule
Method & Clean forward & Perturbation cost & Best configuration & Total SFE \\
\midrule
FedAvg & $B$ & $\approx2B$ & -- & $\approx192$ \\
FwdLLM & -- & $2BP$ & $P{=}5$ & 640 \\
DeComFL & $B$ & $BP$ & $P{=}10$ & 704 \\
FedAHZO & $B$ & $kP$ & $P{=}8,k{=}16$ & 192 \\
\bottomrule
\end{tabular}
\end{table}

\textbf{Local computation.} Table~\ref{tab:local-policy} compares two Direct-protocol operating points using three-seed means and sample standard deviations. The target accuracies are 87\% on CIFAR-100 and 83\% on TinyImageNet. Relative to five local steps, one local epoch improves accuracy by 0.70 points on CIFAR-100 and 1.40 points on TinyImageNet, while reducing rounds to target by 34.6\% and 57.7\%, respectively. We therefore use one epoch as the primary accuracy-oriented setting and retain $K{=}5$ as the lower-compute alternative.
One local epoch corresponds to about seven steps on CIFAR-100 and 14--15 on TinyImageNet, versus five for $K{=}5$. Its accuracy and synchronization benefits therefore require more local computation, especially on TinyImageNet — thus, we position it as an accuracy-oriented operating point rather than a universally resource-saving strategy.

\begin{table}[!t]
\centering
\caption{FedAHZO-Direct local-update comparison.}
\label{tab:local-policy}
\footnotesize
\setlength{\tabcolsep}{2.2pt}
\begin{tabular}{llrr}
\toprule
Dataset & Updates & Accuracy & Rounds to target \\
\midrule
CIFAR-100 & $K{=}5$ & 87.40$\pm$0.26 & 86.7$\pm$5.8 \\
CIFAR-100 & 1 epoch & 88.10$\pm$0.20 & 56.7$\pm$2.9 \\
TinyImageNet & $K{=}5$ & 83.23$\pm$0.23 & 86.7$\pm$10.4 \\
TinyImageNet & 1 epoch & 84.63$\pm$0.25 & 36.7$\pm$7.6 \\
\bottomrule
\end{tabular}
\end{table}

\textbf{Compact-State Protocols.} 
To isolate the communication-computation trade-off, we first verify that the Exact Replay protocol acts as a lossless representation of the Direct protocol. Under identical data, models, seeds, and local-update policies, a trajectory-level audit confirms zero maximum reconstruction error for both the PEFT parameters and momentum states. Consequently, the final accuracy difference ($\Delta$ final) between independently executed Direct and Replay runs is statistically negligible, strictly bounded between $-0.10$ and $+0.04$ points.

With optimization equivalence guaranteed, Table~\ref{tab:replay-results} reveals a clear system-level trade-off. By transmitting only compact seed-scalar transcripts ($J{=}16$), Replay effectively reduces the per-client, per-round payload by 20.0\% to 28.6\%. However, this logical compression shifts the operational burden to the server, where sequential step reconstruction inflates the end-to-end runtime by 1.19$\times$ to 5.06$\times$. Because it explicitly trades server-side compute time for reduced network traffic, we position Replay strictly as a bandwidth-oriented fallback. FedAHZO-Direct remains the default execution path, delivering the same compact-state optimization without the reconstruction overhead.

\begin{table}[t]
\centering
\caption{FedAHZO-Replay protocol trade-off.}
\label{tab:replay-results}
\footnotesize
\setlength{\tabcolsep}{3.5pt}
\begin{tabular}{llrrr}
\toprule
Dataset & Updates & $\Delta$ final & Payload reduction & Runtime ratio \\
\midrule
CIFAR-100 & $K{=}5$ & $-0.03$ & 28.60\% & 5.06$\times$ \\
CIFAR-100 & 1 epoch & $+0.04$ & 28.60\% & 4.69$\times$ \\
TinyImageNet & $K{=}5$ & $-0.03$ & 20.04\% & 1.19$\times$ \\
TinyImageNet & 1 epoch & $-0.10$ & 20.02\% & 1.20$\times$ \\
\bottomrule
\end{tabular}
\end{table}

\subsection{RQ4: Client-Level Parallel Execution}
FedAHZO preserves the standard round-level independence of synchronous FL: selected clients read the same immutable global state and execute their local updates independently until aggregation. We evaluate this parallel scaling potential using one and two NVIDIA A30 GPUs (Table~\ref{tab:parallel}). To guarantee correctness, a deterministic consistency check confirms that parallel scheduling produces final model and optimizer states identical to the sequential baseline. Thus, parallel execution safely accelerates the system without altering the underlying federated mathematics.

Assuming equal client runtimes and negligible scheduling overhead, one GPU executes the five clients sequentially, whereas two GPUs complete them in three batches of two, two, and one client. The ideal speedup is therefore $5/3$ (approximately $1.67\times$). Our measured speedups are 1.625$\times$ on CIFAR-100 and 1.676$\times$ on TinyImageNet, closely matching this reference. This concurrency reduces absolute round latency by 38.5\% and 40.3\%, respectively. The evaluation isolates the parallelism available from round-level client independence; shared momentum remains an optimization state rather than the source of concurrency. These measurements reflect single-node, multi-GPU scheduling and do not encompass multi-node network latency or heterogeneous device dynamics.

\begin{table}[t]
\centering
\caption{Single-node client-level scaling.}
\label{tab:parallel}
\setlength{\tabcolsep}{3.5pt}
\begin{tabular}{lrrrr}
\toprule
Dataset & 1 GPU & 2 GPUs & Speedup & Efficiency \\
\midrule
CIFAR-100 & 11.71$\pm$0.08 & 7.20$\pm$0.02 & 1.625$\pm$0.009$\times$ & 81.2\% \\
TinyImageNet & 22.76$\pm$0.06 & 13.58$\pm$0.01 & 1.676$\pm$0.004$\times$ & 83.8\% \\
\bottomrule
\end{tabular}
\end{table}

\subsection{Sensitivity and Convergence}

\textbf{Perturbation-Budget Sensitivity.} The primary configuration allocates $kP{=}128$ perturbed sample evaluations per local step. Table~\ref{tab:budget} establishes target accuracies of 97\% for CIFAR-10 and 87\% for CIFAR-100 to evaluate this allocation. Although larger budgets achieve these targets in fewer communication rounds, they suffer from severe diminishing returns in best accuracy. Specifically, doubling the budget from 128 to 256 on CIFAR-100 yields a marginal improvement of just 0.2 accuracy points. Consequently, we establish 128 as the primary computation-accuracy operating point, while noting that larger budgets remain available as a convergence trade-off for deployments with surplus local compute.

\begin{table}[!t]
\centering
\caption{Perturbation-budget sensitivity.}
\label{tab:budget}
\setlength{\tabcolsep}{5pt}
\begin{tabular}{lrrr}
\toprule
Dataset & Budget $kP$ & Rounds to target & Best accuracy \\
\midrule
CIFAR-10 & 64 & 45 & 97.4 \\
& 128 & 35 & 97.5 \\
& 256 & 30 & 97.7 \\
\midrule
CIFAR-100 & 64 & 75 & 87.4 \\
& 128 & 65 & 88.0 \\
& 256 & 55 & 88.2 \\
& 512 & 40 & 88.8 \\
\bottomrule
\end{tabular}
\end{table}

\textbf{Rounds to Target Across Methods.} Table~\ref{tab:cross-method-target} tracks the communication rounds required to reach target accuracies of 97\% on CIFAR-10, 85\% on CIFAR-100, and 84\% on TinyImageNet. A dash denotes failure to reach the target within 100 rounds. Notably, existing forward-training baselines fail entirely on the many-class tasks. In contrast, FedAHZO successfully reaches all three milestones without backbone backpropagation. While backward training  naturally retains a speed advantage, this comparison highlights FedAHZO's core achievement: successfully unlocking forward-only convergence on complex tasks.

\begin{table}[!t]
\centering
\caption{Rounds to target with ViT-B/16 and BitFit.}
\label{tab:cross-method-target}
\setlength{\tabcolsep}{5pt}
\begin{tabular}{lrrr}
\toprule
Method & CIFAR-10 & CIFAR-100 & TinyImageNet \\
\midrule
FedAvg & 20 & 90 & 75 \\
FedAvgM & 15 & 35 & 45 \\
FwdLLM & -- & -- & -- \\
DeComFL & -- & -- & -- \\
FedAHZO & 35 & 40 & 55 \\
\bottomrule
\end{tabular}
\end{table}

\subsection{Reproducibility and Protocol Consistency}

Direct and Replay use identical initialization, client partitions, sampled-client schedules, clipping, ZO scale, local-update count, and evaluation rounds. Across the 12 complete runs represented in Table~\ref{tab:replay-results}, every replayed client trajectory follows the analytical payload $2S+2H+T_i(8+4J)$ with $J{=}16$. Under matched trajectory inputs, reconstructed PEFT parameters and momentum have zero maximum error, verifying that Replay changes the communication representation rather than the local optimizer transition.

All multi-seed results use seeds 0, 1, and 2 and report sample standard deviation. Rounds to target are computed from the same evaluation indices. Communication values use serialized state sizes and the analytical protocol payload, excluding transport and serialization overhead.

\FloatBarrier
\section{Discussion}
\label{sec:discussion}

\subsection{The Value of Module-Aware Co-Design}
An important limitation of uniform zeroth-order methods is that they treat all network components identically. FedAHZO shifts this paradigm by aligning gradient acquisition directly with the structural role of each module. The newly initialized classification head must construct decision boundaries from scratch, demanding noise-free analytical gradients. Conversely, PEFT parameters merely refine pretrained representations, making them highly receptive to efficient ZO estimation. By concentrating this estimation exclusively on high-loss samples and stabilizing local trajectories with shared momentum, FedAHZO maximizes resource utility. The ablations in Sec.~\ref{sec:ablation} confirm that exploiting these inherent module differences is essential for accurate, backpropagation-free federated adaptation.

\subsection{Choosing a Resource Point}

Minimizing per-step costs rarely guarantees end-to-end efficiency. FedAHZO instead exposes explicit system-level trade-offs to accommodate diverse hardware bottlenecks. Computationally, extended local training accelerates global convergence at the expense of higher client workload. Communication-wise, the Direct protocol prioritizes execution speed via full state synchronization, whereas Exact Replay minimizes network payload by shifting reconstruction overhead to the server. Ultimately, FedAHZO flexibly adapts: shorter local trajectories suit compute-bound devices, while state replay serves strictly bandwidth-constrained networks.

\subsection{From Independent Clients to Parallel Execution}

Sequential execution makes a round wait for clients to finish training one after another. FedAHZO retains the client independence of synchronous FL: selected clients start from common parameters and momentum and train independently until aggregation. They can therefore run simultaneously on separate devices, after which the server aggregates their final states using the original rule. The experiments show shorter round times, and the deterministic consistency check recovers the same final parameters and momentum as sequential execution. FedAHZO thus supports client-level parallelism without changing its local updates or aggregation.

\section{Related Work}
\label{sec:related}

\textbf{Federated and parameter-efficient fine-tuning.} FedAvg enables collaborative training through local-update aggregation~\citep{DBLP:conf/aistats/McMahanMRHA17}, and momentum-based methods improve optimization under heterogeneous data~\citep{DBLP:conf/iclr/ChengHWY24}. PEFT methods such as Adapter, LoRA, and BitFit further reduce trainable and communicated state through small adaptation modules or parameter subsets~\citep{DBLP:conf/iclr/HeZMBN22,DBLP:journals/corr/abs-2403-14608,DBLP:conf/acl/ZakenGR22}. However, conventional PEFT still differentiates through the frozen backbone and retains its activation graph. FedAHZO addresses this remaining dependency with analytical head gradients and ZO PEFT estimates. It retains compact adaptation state while removing the need for backbone backpropagation.

\textbf{ZO federated optimization.} FedZO studies stochastic ZO federated optimization~\citep{FedZO}, while FedMeZO provides theoretical analysis of federated ZO fine-tuning~\citep{FedMeZO}. FwdLLM controls estimation noise through server-side similarity filtering and variance pacing~\citep{FwdLLM}, whereas DeComFL reduces communication through deterministic replay of client-local ZO updates~\citep{DeComFL}. These approaches address update quality or message size, but uniform perturbation across trainable modules leaves the many-class head dependent on noisy estimates. FedAHZO computes an analytical head gradient, concentrates PEFT perturbations on high-loss samples, and shares client momentum across rounds. The evaluated many-class tasks and component ablations support the resulting accuracy and perturbation-work benefits. Direct and Exact Replay then provide explicit communication choices for preserving these updates and their optimizer state.

\textbf{Centralized ZO and alternative forward training.} MeZO uses in-place perturbation to fine-tune language models with inference-like memory~\citep{MeZO}. HELENE and HiZOO improve centralized ZO optimization using layer-wise curvature or Hessian-informed scaling~\citep{HELENE,HiZOO}. These techniques do not by themselves specify how partially participating clients should share optimizer state under non-IID data. FedAHZO supplies this federated mechanism by initializing clients from common parameters and momentum and aggregating both final states, with ablations showing improved accuracy from shared momentum. Forward-forward learning avoids conventional backpropagation through layer-local objectives~\citep{DBLP:journals/corr/abs-2212-13345}, and FedFwd applies this approach to federated learning~\citep{DBLP:journals/corr/abs-2309-01150}. FedAHZO instead retains the supervised task objective, making its analytical and ZO updates directly applicable to the evaluated classification tasks.

\textbf{Positioning.} Reducing trainable state or compressing ZO messages alone leaves a gap between resource savings and useful many-class learning. FedAHZO connects module-specific gradient acquisition with sample selection and shared optimizer state. Its contribution is the resulting communication--computation trade-off, supported by separate measurements of model quality, perturbation work, logical payload, and execution time. Client-level parallel execution further reduces measured round time while preserving the same local updates and aggregation rule.

\section{Limitations and Validity}
\label{sec:limitations}
While FedAHZO demonstrates strong many-class accuracy and resource efficiency, its current scope has specific boundaries. First, the analytical head gradient is strictly derived for linear softmax classifiers under cross-entropy loss, meaning that extending this co-design to generative tasks or complex prediction heads requires further derivation. Second, our parallel speedups are validated in a single-node, multi-GPU environment, so the impact of real-world deployment factors---such as multi-node network latency, device heterogeneity, and stragglers---on scheduling efficiency remains untested. Finally, although the Exact Replay protocol effectively reduces logical network payloads, it introduces tangible server-side reconstruction overhead. Consequently, the net reduction in end-to-end runtime naturally depends on specific physical network bandwidth, making this protocol most advantageous in deployments where communication delays outweigh local compute overhead.

\section{Conclusion}

This work shows that federated fine-tuning can avoid backbone backpropagation without surrendering useful many-class accuracy. FedAHZO replaces a uniform ZO treatment of all trainable modules with module-aware optimization: an analytical head gradient, uncertainty-guided ZO estimation for compact PEFT parameters, and shared momentum across heterogeneous clients. This allocation reduces perturbation work, confines round-wise communication to compact state, and preserves independent client execution. Across three seeds, FedAHZO averages 88.1\% on CIFAR-100 and 84.6\% on TinyImageNet, requires 3.3--3.7$\times$ fewer sample-forward equivalents than the evaluated forward-gradient baselines, and achieves 1.63$\times$ and 1.68$\times$ speedups on two GPUs. Together, the ablations and resource measurements support a broader design principle: matching update fidelity and system resources to module roles enables accurate and efficient federated adaptation of large models.

\section*{Acknowledgements}
The authors used ChatGPT (OpenAI)~\citep{openai2022chatgpt} solely for language polishing
(grammar and wording) of this manuscript. All technical content, analyses, and conclusions
are the authors' own.

\bibliographystyle{IEEEtran}
\bibliography{main}

\end{document}